%% file: main.tex
\include{preamble}

\begin{document}
	
\title{Multi-Task Quantum Reservoir Computing with Optomechanical and Kerr Nonlinearities}

\author{S.W. Parsons-Hall}
\email{s7parson@uwaterloo.ca}
\affiliation{Department of Electrical and Computer Engineering, University of Waterloo, Waterloo, Ontario N2L 3G1, Canada}
\affiliation{Institute for Quantum Computing, \\ University of Waterloo, Waterloo, Ontario N2L 3G1, Canada}

\author{L.C.G. Govia}
\affiliation{Institute for Quantum Computing, \\ University of Waterloo, Waterloo, Ontario N2L 3G1, Canada}
\affiliation{CMC Microsystems, Ottawa, Ontario, K2K 3H4, Canada}

\author{B.D. Hauer}
\email{bhauer@uwaterloo.ca}
\affiliation{Department of Electrical and Computer Engineering, University of Waterloo, Waterloo, Ontario N2L 3G1, Canada}
\affiliation{Institute for Quantum Computing, \\ University of Waterloo, Waterloo, Ontario N2L 3G1, Canada}

\begin{abstract}
Quantum reservoir computing (QRC) has emerged as a promising pathway towards computational advantage by using the dynamics of noisy intermediate-scale quantum (NISQ) devices for neural-network-inspired computation. This work investigates continuous-variable quantum reservoirs based on Kerr and optomechanical nonlinearities, both individually and in combination, as computational resources for multi-task analog information processing. We evaluate each reservoir architecture across phase estimation, I/Q demodulation, and frequency-modulated continuous-wave (FMCW) radar ranging, using a fixed set of operating parameters for each architecture. Comparing full open-system quantum dynamics to equivalent mean-field classical models, we demonstrate task- and architecture-dependent improvements in predictive accuracy. Reservoirs built from a self-Kerr oscillator exhibit modest multi-task performance differences between quantum and classical models. However, optomechanical (OM) and hybrid Kerr–optomechanical (OMK) systems demonstrate improved performance under full master equation simulation, with a reduction in prediction error by several orders of magnitude for both I/Q demodulation and for FMCW range estimation when compared to a classical treatment. Analysis of these performance gains reveals they are caused by a change in computational structure, rather than an increase in effective dimension or a better conditioned feature space, when moving from classical to quantum models. The OM and OMK reservoirs demonstrate a broader distribution of target-aligned information across their measured responses when full quantum dynamics are retained. This quantum-enabled structure remains predictive on unseen data and underlies the observed improvements in predictive accuracy and cross-task computational versatility, highlighting the potential of OM and OMK systems for experimentally realizable, quantum-enhanced information processing.
\end{abstract}

\maketitle

\section{Introduction}
\label{sec:introduction}

A central challenge for noisy intermediate-scale quantum (NISQ) technologies is to identify computational tasks that can benefit from experimentally accessible quantum dynamics before large-scale fault-tolerant quantum processors are available \cite{preskill_quantum_2018}. Much of quantum computing is formulated around the accurate implementation of long sequences of high-fidelity quantum gates, placing stringent requirements on coherence, control, and error correction. An alternative is to explore novel information processing frameworks that can make better use of current devices for near-term advantageous quantum processing.

Quantum reservoir computing (QRC) has recently received increased attention as a candidate for quantum advantage in information processing tasks \cite{fujii_harnessing_2017}. In QRC, nonlinear interaction within a physical quantum system plays a role analogous to the connections in a recurrent neural network, transforming input signals through nonlinear dynamics while retaining a fading memory of past inputs. Rather than training the internal dynamics of the physical system, a classical linear readout is used to interpret nonlinearly correlated measured outputs that encode  information about the input signals, allowing the system to implement a desired computational function. By restricting training to this classical readout, QRC shifts much of the computational burden onto the physical system itself, offering a promising approach to quantum information processing without requiring the stringent gate-control requirements of fault-tolerant quantum computation.

To date, a range of physical frameworks for QRC have been proposed, including superconducting Kerr oscillators \cite{govia_quantum_2021}, cold-atom systems \cite{bravo_quantum_2022, zhu_minimalistic_2025}, and continuous-variable photonic networks \cite{nokkala_gaussian_2021}. Recent years have seen the progression to experimental demonstrations in superconducting-qubit processors \cite{hu_overcoming_2024, connerty_predicting_2026, ricci_quantum_2026}, bosonic circuit-QED reservoirs \cite{senanian_microwave_2024, carles_experimental_2026}, and multimode optical systems \cite{paparelle_experimental_2026}. Additionally, there have been continued proposals increasing the scope of possible tasks that might be addressed by QRC, including demonstrations that full gate-based quantum algorithms can be implemented with high fidelity via QRC architectures \cite{ghosh_realising_2021}, and identify promising routes toward scaling the computational resources of quantum reservoirs \cite{dudas_quantum_2023,kalfus_hilbert_2022}. More broadly, recent theoretical developments in quantum machine learning (QML) have identified reservoir-like architectures as promising  alternatives to variational quantum circuits, motivating the study of how intrinsic quantum dynamics and correlations can be exploited as computational resources without requiring extensive optimization of the underlying quantum system \cite{xiong_fundamental_2025,ivaki_optimal_2026,kobayashi_edge_2026, holmes_connecting_2022}. Together, these developments establish QRC as an experimentally realizable and compelling framework for near-term quantum information processing and as a NISQ-era QML candidate, motivating the investigation of additional QRC resources.

Although reservoir computing is inherently capable of addressing a variety of computational tasks through retraining its linear readout, most investigations of QRC have focused on demonstrating performance on individual benchmark problems, often optimizing the reservoir's physical parameters for a specific task. While such demonstrations establish the computational potential of a given architecture, they do not necessarily establish its versatility as a task-independent information processing resource. This distinction is particularly important for near-term quantum hardware, where repeatedly reconfiguring or optimizing a physical system for different tasks may introduce substantial experimental overhead. Demonstrating strong performance across multiple tasks using a fixed set of physical parameters corresponding to a single device would therefore provide stronger evidence of a reservoir's practical utility. This motivates the investigation of quantum systems whose native nonlinear dynamics can support a broad range of information processing tasks.

Cavity optomechanics offers a particularly robust platform for QRC, as it combines nonlinear interactions, multimode dynamics, memory spanning multiple timescales, and experimentally accessible continuous measurement within a single physical architecture \cite{aspelmeyer_cavity_2014}. The dispersive optomechanical interaction is realized between an electromagnetic cavity and a mechanical oscillator, with the mechanical frequency typically orders of magnitude smaller than the cavity frequency. Here the radiation pressure exerted by the intracavity field modifies the mechanical motion, which in turn shifts the cavity resonance. This reciprocal coupling produces nonlinear, history-dependent dynamics across distinct characteristic timescales, providing the essential ingredients for temporal information processing. Moreover, optomechanical systems can be realized across various experimental platforms, including microfabricated Fabry-Perot cavities \cite{metzger_FPcavity_2004, kleckner_FPcavity_2006, groblacher_FPcavity_2009}, whispering-gallery-mode systems \cite{rokhsari_WGM_2005, anetsberger_WGM_2009, kim_WGM_2013, hauer_WGM_2018}, on-chip superconducting circuits at microwave \cite{regal_circuit_2008,teufel_circuit_2011} and millimeter-wave \cite{hauer_mmwave_2021} frequencies, membrane-in-the-middle cavities \cite{thompson_MIM_2008, reinhardt_MIM_2016}, ultracold atoms \cite{brennecke_BEC_2008}, photonic crystal nanobeams \cite{eichenfield_PCnanobeam_2009, eichenfield_PCnanobeam_2009_2}, levitated nanoparticles \cite{gieseler_nanoparticle_2012}, and superfluid helium \cite{delorenzo_superfluid_2014, rojas_superfluid_2015,harris_superfluid_2016, kashkanova_superfluid_2017}, leaving considerable flexibility in their system parameters. Such systems have demonstrated numerous quantum phenomena in mechanical and electromagnetic modes, including preparation into ground \cite{teufel_GScooling_2011, chan_GScooling_2011, delic_GScooling_2020}, squeezed \cite{purdy_squeeze_2013, safavinaeini_squeeze_2013, wollman_squeeze_2015, lecocq_squeeze_2015}, and single-quanta \cite{hong_singlequanta_2017} quantum states, as well as entanglement between these degrees of freedom \cite{palomaki_entangle_2013, riedinger_entangle_2018, ockeloenkorppi_entangle_2018, kotler_entangle_2021}. Furthermore, their output fields can be accessed directly through homodyne detection \cite{regal_circuit_2008, schliesser_homodyne_2008, macdonald_homodyne_2015}, allowing the nonlinear response of the quantum system to serve as a real-time quantum computational resource.

In this paper, we investigate the QRC capabilities of optomechanical systems alongside previously investigated single-mode Kerr reservoirs \cite{govia_quantum_2021}. We study the robust cross-task performance for a universal parameter set for each device, demonstrating orders of magnitude improvement in phase estimation, I/Q demodulation, and frequency-modulated continuous-wave (FMCW) radar range estimation for the quantum optomechanical reservoirs. These results establish the potential of optomechanical quantum reservoirs for versatile, task-independent physical information processing and identify a promising pathway toward experimentally realizable quantum-native computation on near-term hardware. To our knowledge, this work provides the first investigation of QRC using the nonlinear radiation-pressure dynamics of optomechanical cavities, demonstrating the potential for substantial improvements over corresponding classical reservoirs across multiple signal-processing tasks.

\section{Background}

\subsection{Physical Reservoir Computing}
\label{sec:res-comp}

Physical reservoir computing uses the dynamical response of a nonlinear physical system as a computational resource \cite{tanaka_recent_2019, liang_physical_2024}. An input waveform $u(t)$ drives a system whose internal parameters remain fixed during training. Instead, only a comparatively simple linear readout is trained using the measured system response. The reservoir therefore acts as a fixed, nonlinear, history-dependent transformation from an input waveform to a set of experimentally accessible features. A useful physical reservoir must perform several functions. First, its instantaneous state should depend nonlinearly on the applied input, allowing relationships that are not linearly accessible from the raw signal to emerge in the system response. Second, the dynamics should have some fading memory, such that the response at a given time depends on the interaction of current and recent inputs $u(t)$. Finally, this response must remain sufficiently reproducible such that similar inputs generate reliable measurement trajectories.

The observables of the physical system are sampled according to a chosen protocol. For each injected input waveform, an observable $x(t)$ is measured at $d$ sampling times $t_1,\ldots,t_d$ before the next input injection. This temporal multiplexing produces multiple readout features from a single input waveform and physical observable. For the $i$-th input example, the resulting feature vector takes the form \cite{govia_quantum_2021,appeltant_information_2011}
\begin{equation}
\mathbf{s}_i = [x_i(t_1),x_i(t_2),\ldots,x_i(t_d)].
\end{equation}
For $M$ labelled input waveforms, the feature vectors are assembled into the rows of the signal or design matrix \cite{goodfellow_deep_2016}
\begin{equation}
S = \begin{bmatrix}
\mathbf{s}_1 \\ \mathbf{s}_2 \\ \vdots \\\mathbf{s}_M
\end{bmatrix} \in \mathbb{R}^{M\times d}.
\label{eq:s matrix}
\end{equation} 
Meanwhile, the corresponding desired outputs form the target matrix
\begin{equation}
Y \in \mathbb{R}^{M\times p},    
\end{equation}
where $p$ is the number of quantities to be inferred from each waveform. The readout is taken to be linear in the measured reservoir features, giving an estimate of the ground truth value of our desired output $Y$, which we label $\widetilde Y$ and calculate as 
\begin{equation}
    \widetilde Y = S W_{\text{out}}.
    \label{eq:linear readout}
\end{equation}
Here $W_{\text{out}} \in \mathbb{R}^{d\times p}$ is the readout weight matrix calculated during the training phase to map measured reservoir features to the desired target quantities. A counterintuitive result underlying much of reservoir computing is that complex nonlinear information-processing tasks can be performed using the simple linear readout given by Eq.~\eqref{eq:linear readout}, provided that the underlying physical dynamics generate a sufficiently rich set of features. By mapping inputs into a high-dimensional feature space, the reservoir allows linear regression to identify combinations of measured observables that encode information otherwise difficult to extract directly from the input signals \cite{tanaka_recent_2019,goodfellow_deep_2016,cover_geometrical_1965}.

In practice, it is often the case that temporal feature vectors have some correlation, and so some directions of the feature space are only weakly represented in the training data. Ordinary least-squares linear regression might assign large weights to these directions, making the fitted readout sensitive to noise and finite training data. We therefore employ ridge (Tikhonov) regression to obtain the linear readout weights \cite{goodfellow_deep_2016,govia_quantum_2021},
\begin{equation}
W_{\mathrm{out}}
=
\bigl(S^{\mathsf T}S+\lambda I\bigr)^{-1}
S^{\mathsf T}Y,
\label{eq: regression train}
\end{equation}
where $\lambda\geq 0$ controls the regularization strength. Regularization suppresses excessive reliance on feature-space directions that are weakly constrained by the training data, improving numerical stability and reducing the risk of overfitting. This is particularly important when temporally sampled reservoir features are highly correlated. We select the value of $\lambda$ by minimizing prediction error on a validation dataset, with the testing set reserved exclusively for final performance evaluation. It is worth noting that the sampling times, observation window, choice of observable, and number of measurements are fundamental elements of the computation. These hyperparameters can potentially expand the accessible feature space substantially if well-tuned, allowing a system with only a few physical modes to generate many readout features through its time-dependent response. However, these additional features are only computationally useful provided they encode distinct, reliably measurable, and task-relevant information about the input. 

\subsection{Quantum Cavity Optomechanics}
\label{subsec:optomechanics}

Cavity optomechanics offers a natural physical platform for reservoir computing, combining nonlinear multimode interactions, multiple dynamical timescales, and considerable flexibility in engineering its physical parameters. Furthermore, optomechanical cavities have demonstrated numerous quantum phenomena, including ground state cooling \cite{teufel_GScooling_2011, chan_GScooling_2011, delic_GScooling_2020}, squeezing \cite{purdy_squeeze_2013, safavinaeini_squeeze_2013, wollman_squeeze_2015, lecocq_squeeze_2015}, and entanglement \cite{palomaki_entangle_2013, riedinger_entangle_2018, ockeloenkorppi_entangle_2018, kotler_entangle_2021} in electromagnetic and mechanical systems. In the simplest setting, an electromagnetic cavity mode is coupled to a mechanical mode through radiation pressure: the intracavity field exerts a force on the mechanical oscillator, while the resulting mechanical displacement shifts the cavity resonance \cite{aspelmeyer_cavity_2014}. This reciprocal dispersive interaction produces a nonlinear, history-dependent response to an applied drive, allowing the mechanical mode to act as a dynamical degree of freedom for storing and transforming information.

\begin{figure}
    \centering
    \includegraphics[width=0.9\linewidth]{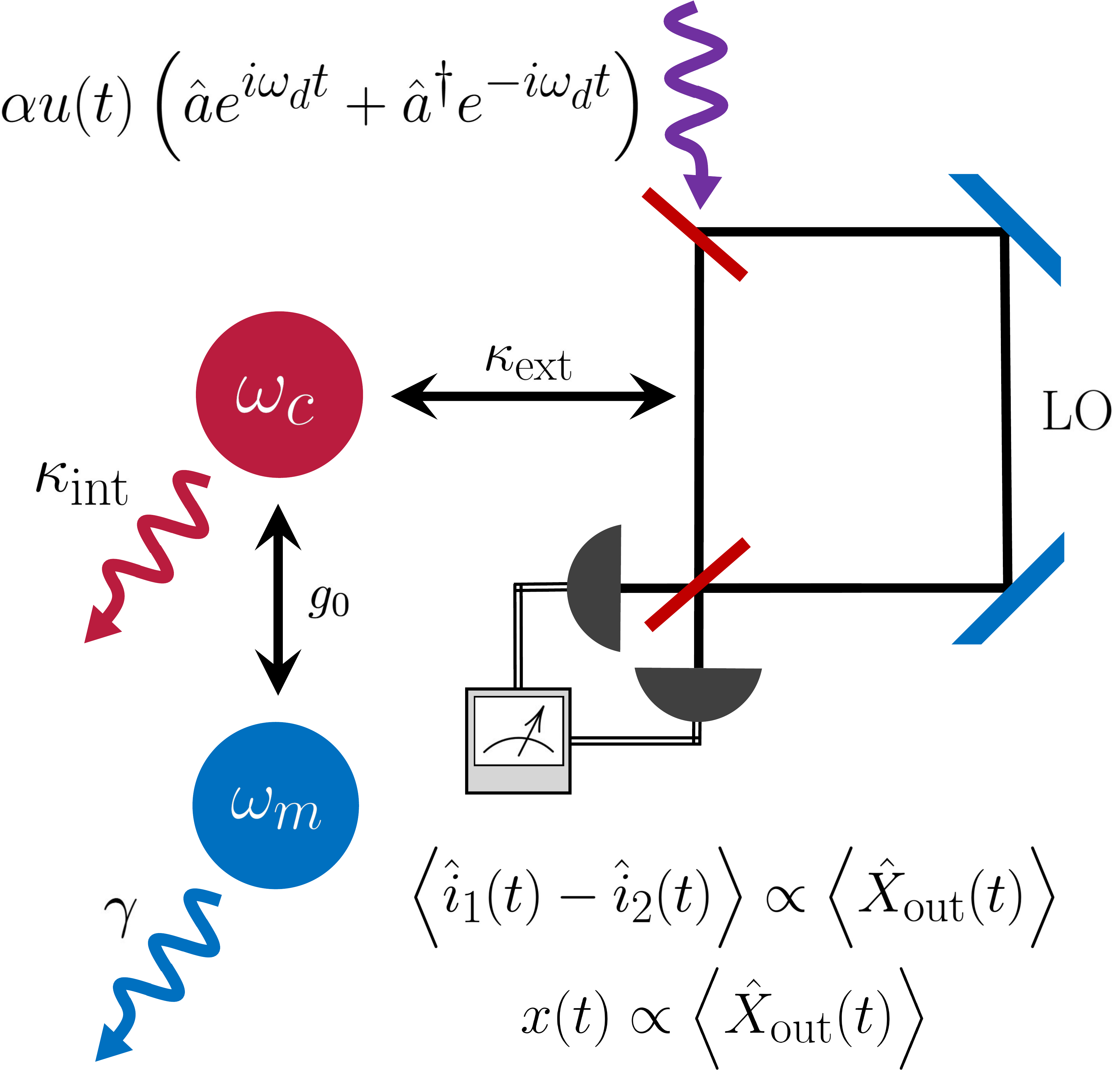}
    \caption{A two-mode optomechanical system interrogated by homodyne measurement. A drive signal at frequency $\omega_d$ modulated by the input signal $\alpha u(t)$ is injected into a transmission line coupled at a rate $\kappa_{\text{ext}}$ to a cavity with a resonant frequency $\omega_c$. The cavity interacts via a dispersive optomechanical interaction with a single-photon coupling rate $g_0$ to a mechanical mode with resonant frequency $\omega_m$. Both modes dissipate energy into zero-temperature baths with loss rates $\kappa$ and $\gamma$ for the cavity and mechanical mode, respectively. We measure the signal output from the cavity into the transmission line versus time as our reservoir observable via a balanced homodyne measurement. Physically, this measurement would be realized by interfering the signal output from the cavity with a local oscillator (LO) and measuring the difference in observed signal (here represented as currents $\hat{i}_1$ and $\hat{i}_2$) on a balanced photodetector.}
    \label{fig:system cartoon}
\end{figure}

Formally, we consider a two-mode bosonic system consisting of a cavity mode with photonic annihilation operator $\hat a$ and resonance frequency $\omega_c$ coupled to a mechanical mode with phononic annihilation operator $\hat b$ and resonance frequency $\omega_m$. The Hamiltonian for such a system is written in the lab frame as, 
\begin{equation}
    \frac{\hat H_0}{\hbar} = \omega_c \hat a ^\dagger \hat a + \omega_m \hat b^\dagger \hat b + g_0\hat a ^\dagger \hat a(\hat b + \hat b^\dagger)
\end{equation}
where $g_0$ is the single-photon optomechanical coupling rate \cite{aspelmeyer_cavity_2014}. Note that for dispersively coupled optomechanical systems, the cavity mode resonates at a much higher frequency than the mechanical mode, such that $\omega_c \gg \omega_m$. As illustrated in Fig.~\ref{fig:system cartoon}, the cavity is coupled to an external transmission line at rate $\kappa_{\text{ext}}$, through which an input waveform is injected and the resulting cavity response is measured. The cavity additionally experiences internal loss at a rate $\kappa_{\text{int}}$, giving a total cavity loss rate of $\kappa = \kappa_{\text{ext}} + \kappa_{\text{int}}$.

We encode the input signal as a real, dimensionless waveform $u(t)$, which modulates the amplitude of a coherent pump oscillating at frequency $\omega_d$. Defining the cavity drive amplitude as $\alpha = \sqrt{\kappa_{\text{ext}}P_\text{in}/\hbar \omega_d}$, where $P_\text{in}$ is the drive power incident on the cavity, the driving Hamiltonian takes the form
\begin{equation}
    \frac{\hat H_{\mathrm{drive}}(t)}{\hbar}
    =
    \alpha u(t)
    \left(
        \hat a e^{i\omega_d t}
        +
         \hat a^\dagger e^{-i\omega_d t}
    \right).
\end{equation}
Transforming to the frame rotating at the drive frequency, the total system Hamiltonian $\hat{H} = \hat{H}_0 + \hat{H}_{\rm drive}$ becomes 
\begin{equation}
\begin{aligned}
    \frac{\hat H}{\hbar}
    =
    -\Delta\hat a^\dagger\hat a
    +
    \omega_m\hat b^\dagger\hat b
    +
    g_0\hat a^\dagger\hat a
    (\hat b+\hat b^\dagger)
    +
    \alpha u(t)
    (\hat a+\hat a^\dagger),
    \label{eq:main om hamiltonian}
\end{aligned}
\end{equation}
with the detuning $\Delta  =\omega_d-\omega_c$. We model the cavity and mechanical modes as coupled to independent, zero-temperature Markovian baths, with dissipation described by standard local Lindblad operators. The resulting density operator evolves according to the Lindblad master equation \cite{breuer_theory_2002,nunnenkamp_single-photon_2011}
\begin{equation}
    \frac{d}{dt} \hat \rho = -\frac{i}{\hbar}[\hat{H},\hat \rho] + \kappa\mathcal{D}[\hat{a}]\hat \rho + \gamma\mathcal{D}[\hat{b}]\hat \rho.
    \label{eq:om ME}
\end{equation}
where $\gamma$ is the mechanical dissipation rate and 
\begin{equation}
\mathcal{D}[\hat{o}]\hat \rho = \hat{o}\hat \rho \hat{o}^\dagger - \frac{1}{2}\{\hat{o}^\dagger \hat{o},\hat \rho \},
\end{equation}
is the Lindblad superoperator.

To identify how the input waveform couples to the cavity, we define the canonical quadratures
\begin{equation}
    \hat X = \frac{\hat a+\hat a^\dagger}{\sqrt{2}},
    \qquad
    \hat P = \frac{\hat a-\hat a^\dagger}{i\sqrt{2}},
\end{equation}
which satisfy $[\hat X,\hat P]=i$. For reservoir readout, we consider homodyne detection
of the outgoing cavity field along the $X$ quadrature, defined as
\begin{equation}
    \hat X_{\mathrm{out}}(t)
    =
    \frac{
    \hat a_{\mathrm{out}}(t)
    +
    \hat a_{\mathrm{out}}^\dagger(t)
    }{\sqrt{2}}.
\end{equation}
Assuming a highly over-coupled cavity where the external port coupling is much larger than the internal loss rate, such that $\kappa_{\text{ext}}\gg \kappa_{\text{int}}$ and $\kappa \approx \kappa_{\text{ext}}$, we use the input--output relation \cite{walls_quantum_2025,vool_introduction_2017}
\begin{equation}
    \hat a_{\mathrm{out}}(t)
    =
    \hat a_{\mathrm{in}}(t)
    -
    \sqrt{\kappa}\hat a(t),
\end{equation}
resulting in the output quadrature
\begin{equation}
    \hat X_{\mathrm{out}}(t)
    =
    \hat X_{\mathrm{in}}(t)
    -
    \sqrt{\kappa}\hat X(t).
\end{equation}
Although the driving Hamiltonian is proportional to $\hat X$, it generates a displacement along the conjugate quadrature $\hat P$. The coherent input therefore has no mean $X$-quadrature component, such that $\langle\hat X_{\mathrm{in}}(t)\rangle=0$. 
Information encoded in the driven quadrature is subsequently coupled into the measured quadrature through the internal system dynamics. Consequently, in the overcoupled limit,
\begin{equation}
    \langle\hat X_{\mathrm{out}}(t)\rangle
    =
    -\sqrt{\kappa}\langle\hat X(t)\rangle.
    \label{eq:om_output}
\end{equation}
In our numerical simulations, we use the normalized intracavity quadrature expectation value
\begin{equation}
    x(t)
    =
    \operatorname{Tr}[\hat\rho(t)\hat X]
    =
    -\frac{
    \langle\hat X_{\mathrm{out}}(t)\rangle
    }{\sqrt{\kappa}} = \langle \hat{X}(t) \rangle
    \label{eq:om_observable}
\end{equation}
as the reservoir observable, which in this case simply corresponds to the expectation value of the cavity's $X$ quadrature. Because this observable is directly proportional to the mean output of a continuously accessible homodyne quadrature, the reservoir can perform nonlinear quantum information processing in real time. The driven open-system dynamics transform the input waveform as it is received, without requiring full quantum-state tomography or reconstruction before readout.

An alternative description of the quantum dynamics of an open optomechanical system is via the coupled quantum Langevin equations corresponding to the Hamiltonian in Eq.~\eqref{eq:main om hamiltonian}, which are given by \cite{aspelmeyer_cavity_2014}
\begin{align}
\label{eq:om_langevin_a}
\dot{\hat a}
={}&
\left(i\Delta-\frac{\kappa}{2}\right)\hat a
-ig_0\hat a(\hat b+\hat b^\dagger)
-i\alpha u(t)+
\sqrt{\kappa}
\hat a_{\mathrm{i}}, \\
\label{eq:om_langevin_b}
\dot{\hat b}
={}&
\left(-i\omega_m-\frac{\gamma}{2}\right)\hat b
-ig_0\hat a^\dagger\hat a
+\sqrt{\gamma}\,
\hat b_{\mathrm{i}}.
\end{align}
Here, $\hat a_{\mathrm{i}}$ and $\hat b_{\mathrm{i}}$ represent independent, zero-mean operators associated with noise entering the cavity and mechanical modes through their internal loss channels. From these differential equations, we can define an equivalent classical model by setting $a = \langle \hat a\rangle$, and  $b = \langle \hat b\rangle$. This transforms the Langevin equations into a straightforward system of classical differential equations
\begin{align}
    \dot a
    &=
    \left(
        i\Delta-\frac{\kappa}{2}
    \right)a
    -ig_0 a(b+b^*)
    -i\alpha u(t),
    \label{eq:om meanfield a} \\
    \dot b
    &=
    \left(
        -i\omega_m
        -\frac{\gamma}{2}
    \right)b
    -ig_0 |a|^2.
    \label{eq: om meanfield b}
\end{align}
To arrive at these classical equations of motion we apply a mean-field factorization, replacing operator correlations by products of first moments. For example,
$
    \langle \hat a(\hat b+\hat b^\dagger)\rangle
    \rightarrow
    \langle \hat a\rangle
    \left(
        \langle \hat b\rangle
        +
        \langle \hat b\rangle^*
    \right) = a(b + b^*),
$
and
$
    \langle \hat a^\dagger \hat a\rangle
    \rightarrow
    |\langle \hat a\rangle|^2 = |a|^2.
$ 
These classical equations preserve the same drive, dissipation rates, resonance frequencies, and optomechanical coupling as the quantum model, but discard quantum fluctuations and correlations beyond mean field. As a result, they provide a natural classical benchmark for understanding how much reservoir performance arises from the classical nonlinear optomechanical dynamics compared to genuinely quantum features of the full open-system evolution.

The optomechanical interaction is particularly useful for reservoir computing because its response is inherently state dependent. Two input waveforms with the same instantaneous value $u(t)$ can produce different cavity responses if they arrive after different input histories, since the mechanical state retains information about earlier cavity occupation. The mechanical mode therefore acts as a dynamical memory rather than simply as an additional instantaneous nonlinearity. At the same time, the distinct cavity and mechanical frequencies, along with their corresponding decay rates, introduce multiple characteristic timescales into the response. The cavity can respond rapidly to changes in the drive, while the mechanical mode can evolve more slowly and preserve information over a longer interval. This separation of timescales can generate a rich temporal feature set when the cavity response is sampled at multiple times.

Experimentally, there are limitations on the dispersive coupling strength in state-of-the-art optomechanical devices, generally reaching an upper limit of $g_0/\kappa \sim0.01$ \cite{teufel_circuit_2011, chan_g0kappa_2012}. However, we do not view this as a major obstacle to experimental implementation. In our simulations, stronger optomechanical coupling did not necessarily translate to improved quantum performance, and the unconstrained cross-task optimized values of $g_0/\kappa$ are already within an order of magnitude of the experimentally accessible regime. Modest adjustments to the operating parameters may therefore be sufficient to accommodate this constraint without substantially compromising performance. Furthermore, for applications where stronger dispersive interactions are required, equivalent optomechanical couplings can be engineered on-chip in superconducting circuits \cite{bothner_OMcircuit_2021, rodrigues_OMcircuit_2021, rodrigues_OMcircuit_2022, rodrigues_photon_2024}. Here a low-frequency microwave mode takes the place of a mechanical resonator, providing an alternative route to substantially larger effective coupling strengths if necessary.

\subsection{Kerr Nonlinearities}

Previous works in QRC have proposed self-Kerr nonlinearities as an accessible computational resource available to a wide range of physical platforms, including $\chi^3$ optical systems \cite{pauwels_distributed_2019}, and on superconducting hardware through Josephson nonlinearities \cite{angelatos_reservoir_2021,carles_experimental_2026}. A driven cavity mode with a self-Kerr nonlinearity realizes a Hamiltonian in the drive frame of
\begin{align}
    \hat H _K/\hbar &= - \Delta \hat a^\dagger \hat a+ K \hat a^\dagger \hat a \hat a^\dagger \hat a + \alpha u(t)(a+a^\dagger),
\end{align}
where $K$ characterizes the strength of the Kerr nonlinearity that is quadratic in the cavity number operator $\hat n_a = \hat{a}^\dag \hat{a}$. This self-Kerr interaction results in a shift in the resonance frequency of the cavity by an amount $K$ per added photon. Undergoing an identical mean-field approximation procedure to the optomechanical case, we find a classical equivalent model of the form
\begin{equation}
\dot a
= \left(
        i\Delta-\frac{\kappa}{2}
    \right)a-iK(2|a|^2+1)a -i\alpha u(t).
\end{equation}
For a more explicit treatment of this derivation, see Govia \textit{et al.} \cite{govia_quantum_2021}.

Unlike the optomechanical interaction, the self-Kerr nonlinearity acts entirely within one mode, in practice creating an anharmonic oscillator. By contrast, the dispersive optomechanical interaction, which couples the cavity occupation to the displacement of the mechanical mode, is fundamentally nonlinear via a two-mode interaction. Because these terms operate independently, it raises the question if these differently structured, independently-tunable nonlinear resources can be used jointly to augment reservoir performance. To investigate this, we extend the optomechanical Hamiltonian by adding the Kerr nonlinear term acting on the cavity mode
\begin{equation}
\begin{aligned}
\frac{\hat H}{\hbar} =&
-\Delta\,\hat a^\dagger\hat a
+
\omega_m\hat b^\dagger\hat b +
g_0\hat a^\dagger\hat a(\hat b+\hat b^\dagger) \\
&+ K \hat a^\dagger \hat a \hat a^\dagger \hat a +
    \alpha u(t)
    (\hat a+\hat a^\dagger).
    \label{eq:OMK Hamiltonian}
\end{aligned}
\end{equation}
Such a Hamiltonian could be experimentally realized by fabricating an optomechanical cavity using a nonlinear optical material \cite{jiang_Kerr_2016, shi_Kerr_2022, li_Kerr_2026} or by coupling Josephson junctions to superconducting electromechanical systems \cite{pirkkalainen_Kerr_2013, pirkkalainen_Kerr_2015, lecocq_Kerr_2015, rodrigues_OMcircuit_2022, bera_Kerr_2024}.

By setting $K = 0$ in Eq.~\eqref{eq:OMK Hamiltonian}, we can regain the dispersive optomechanical Hamiltonian given in Eq.~\eqref{eq:main om hamiltonian}. Likewise, by setting $g_0 = 0$, we can decouple the mechanical mode from the cavity, resulting in a standalone self-Kerr cavity. Finally, by applying the same mean-field approximation to the combined Kerr-optomechanical Hamiltonian, we obtain a classical model incorporating both the optomechanical and self-Kerr nonlinearities. The resulting equation of motion for the classical cavity amplitude is given by
\begin{equation}
\dot{a}=
\left(i\Delta-\frac{\kappa}{2}\right)a
-i g_{0}a\left(b+b^{*}\right)
-iK\left(2\lvert a\rvert^{2}+1\right)a
-i\alpha u(t),
\label{eq: OMK a meanfield}
\end{equation}
with the corresponding coupled mechanical equation of motion remaining unchanged from the optomechanics-only case in Eq.~\eqref{eq: om meanfield b}. For the remainder of this work, we compare the single-mode self-Kerr reservoir (Kerr), the optomechanics-only reservoir (OM), and a reservoir combining both of these effects (OMK) under identical  inputs and readout procedures. 

\section{Simulation and Readout Protocol}
\label{sec:simulation-methods}

For each reservoir architecture, we select one nominal operating point and retain it across phase estimation, I/Q demodulation, and FMCW range estimation. The physical reservoir is not reoptimized for each task; only the applied waveform and trained linear readout change. Within each realization, the quantum model and its paired mean-field classical description use identical physical parameters, input waveforms, sampling times, and disorder perturbations. The nominal operating points are given in Table~\ref{tab: TABLE physical parameters}. Here, we introduce the characteristic input frequency \(\omega_u\), and the input-waveform amplitude scaling parameter \(A\), such that the effective amplitude of an injected signal is $\alpha A$. The distinction between $\alpha$ and $A$ allows us to independently parameterize the physical operating regime of the reservoir through the nominal drive strength \(\alpha\) and the information encoded in the input waveform through its relative amplitude \(A\). We also introduce the observation window \(\tau_s\), over which each independently initialized reservoir is driven by an input waveform and its response is sampled at 24 uniformly spaced times. We express this duration in units of the cavity photon lifetime \(1/\kappa\), such that \(\kappa\tau_s\) characterizes the observation window relative to the intrinsic electromagnetic dissipation timescale of each reservoir.

\begin{table}[t]
\centering
\begin{tabular}{c|ccc}
\hline
Parameter
& Kerr
& OM
& OMK \\
\hline
Hilbert-space cutoff \(N\)
    & 8 & 6 & 6 \\
\(\omega_m/\kappa\)
    & -- & 0.562 & 0.467 \\
\(\gamma/\kappa\)
    & -- & 0.1431 & 0.0012 \\
\(\alpha/\kappa\)
    & 1.386 & 0.353 & 0.123 \\
\(g_0/\kappa\)
    & -- & \(-0.284\) & \(-0.300\) \\
\(K/\kappa\)
    & 0.193 & -- & 0.057 \\
\(\omega_u/\kappa\)
    & 2 & 2 & 1 \\
\(\Delta/\kappa\)
    & \(-2\) & \(-2\) & \(-1\) \\
\(\kappa\tau_s\)
    & 9.48 & 4.21 & 5.26 \\
\hline
\end{tabular}
\caption{Nominal dimensionless operating parameters used for the Kerr, OM, and OMK reservoirs, including Hilbert-space cutoff $N$. All frequencies and rates are expressed relative to the cavity linewidth \(\kappa\), and the observation window \(\tau_s\) is expressed in units of the cavity photon lifetime \(1/\kappa\). These single operating points  are retained for all three inference tasks.
\label{tab: TABLE physical parameters}
}
\end{table}

The nominal operating parameters were obtained through a two-stage optimization procedure. First, we employed a parallelized Bayesian optimization using the tree-structured Parzen estimator (TPE) algorithm \cite{ozaki_multiobjective_2020,bergstra_algorithms_2011} implemented in Optuna \cite{akiba_optuna_2019} to identify promising regions of the physical parameter space, minimizing the cross-task quantum error. Although this approach efficiently explored a broad range of configurations, the strongest multi-task performance was found to be concentrated within a narrower parameter regime. We therefore adopted a second, tournament-style optimization procedure. Here, randomly generated parameter sets within these promising regions were evaluated head-to-head across the considered tasks, with the more efficient reservoir moving on to the next round. The expediency of this tournament-style approach facilitated rapid iteration over task definitions and input-encoding protocols while identifying physical operating points that performed well across multiple tasks.

The optimization searches covered a broad dimensionless parameter space. For all reservoir families, the searches included \(0.20 < \kappa\tau_s < 32\), \(\Delta/\kappa \in \{-2,-1,0,1,2\}\), \(\omega_u/\kappa \in \{0.2,0.5,1,2\}\), \(0.1 < \alpha/\kappa < 50\). The joint OM and OMK tournament additionally sampled \(0.08 < \omega_m/\kappa < 5\) and \(10^{-3} < \gamma/\kappa < 0.2\). Both signs of the optomechanical coupling were considered using \(10^{-3}<|g_0|/\kappa<0.5\), with the upper limit of $|g_0/\kappa|=0.5$ to restrict the search to near-term device capabilities. For the Kerr and OMK reservoirs, the search was held to \(10^{-3} < |K|/\kappa < 0.2\), whereas \(K\) was fixed to zero for the purely optomechanical reservoir. Parameters spanning several orders of magnitude were sampled logarithmically.

To demonstrate robustness to natural device-to-device parameter variation, we construct an ensemble of 101 parameter sets around each nominal operating point using independent multiplicative Gaussian disorder. For a varied parameter \(\theta\), realization \(j\) is assigned
\begin{equation}
    \theta_{j}
    =
    \theta_{0}\left(1+\delta\xi_{j,\theta}\right),
\end{equation}
where $\xi_{j,\theta}$ is drawn from a zero-mean normal distribution with the relative disorder strength $\delta=0.05$ resulting in a 5\% standard deviation about the nominal value $\theta_0$. The random variables are sampled independently for every parameter and realization, and paired quantum and classical models receive the same perturbed values. For the Kerr reservoir, disorder is applied independently to \(\omega_u\), \(\kappa\), \(\alpha\), and \(K\). For the OM and OMK reservoirs, it is applied to \(\omega_u\), \(\kappa\), \(\gamma\), \(g_0\), \(\alpha\), and \(K\), with \(K=0\) remaining identically zero for the OM architecture. The detuning and observation window are held exactly constant, and all reservoirs are simulated with zero thermal occupation.

We use disjoint training, validation, and test sets for every task and reservoir realization. The largest training set contains 1000 examples, and learning curves use the nested subsets $M_{\text{train}}\in\{1,3,10,30,100, 300,1000\}$. Each realization also contains 300 validation examples and 1000 test examples, sampled independently of the training set. For each input, the classical and quantum equations are time-evolved over the same observation interval. The readout observable is the cavity $X$ quadrature: $x_{\mathrm{q}}(t) = \operatorname{Tr}[\hat \rho(t)\hat X(t)]$ for the quantum model, which reduces to $\sqrt{2}\,\operatorname{Re}[ a(t)]$ for the classical model. We sample this observable at 24 uniformly spaced times over the observation interval. These samples form the raw feature vector
\begin{equation}
    \mathbf{s}_i=\bigl[x_i(t_1),\ldots,x_i(t_{24})\bigr].
\end{equation}
For each task, model, realization, and training-set size, we fit an independent ridge readout to the raw feature matrix. With $S_M$ denoting the first $M$ training rows, the fitted weights are trained following Eq.~\eqref{eq: regression train}. The implementation evaluates $\lambda\in\{10^{-12},10^{-11},\ldots,10^{-1},1\}$ using a numerically stable singular-value decomposition. We select the $\lambda$ that minimizes error on the 300-example validation set, without fitting on or otherwise using the test set, and report the resulting prediction error on the 1000-example test set. For a scalar target $y$ with an estimated value of $\tilde y$, the root-mean square error (RMSE) for a test set of size $T$ is
\begin{equation}
    \operatorname{RMSE}
    =\sqrt{\frac{1}{T}\sum_{i=1}^{T}
    \left(\tilde y_i-y_i\right)^2}.
    \label{eq:rmse}
\end{equation}
All reported statistics are formed from these per-oscillator test set RMSE values. Neither validation examples nor test examples enter the training-feature geometry diagnostics discussed in Sec. \ref{sec:analysis}.

Hilbert-space truncation error was monitored using a canonical-commutation diagnostic $\max_t|\operatorname{Tr}([\hat a,\hat a^\dagger]\rho(t))-1|$ \cite{govia_quantum_2021}, the maximal value of which is evaluated for each mode and required to remain below $0.01$. Similarly, during the final stage of optimization, candidate parameter sets were repeated at Hilbert space cutoff $N+2$, and evaluated based on differences to their change in task-level prediction error and relative Frobenius-norm difference, both of which remained below a $1\%$ tolerance. All open quantum system simulations were performed using Dynamiqs \cite{guilmin2025dynamiqs}, with parameter searches implemented in parallel on CPU or GPU as appropriate.

\section{Results}

Using the quantum (Eqs.~\eqref{eq:om ME}) and \eqref{eq:OMK Hamiltonian}) and classical (Eqs.~\eqref{eq: om meanfield b} and \eqref{eq: OMK a meanfield}) models, we simulate the reservoir response to various input signals $u(t)$, performing a continuous measurement of the $\hat X_{\text{out}}$ quadrature as our reservoir observable. To investigate the information processing capacity of these systems, we demonstrate their capabilities on three increasingly sophisticated benchmarking tasks. First, we simulate a simple phase estimation task \cite{govia_quantum_2021}, where a sine wave with an unknown phase is injected into the cavity mode, and the target is to predict the phase based on the reservoir response. Second, we investigate the recovery of the I/Q components of a sine wave where both the phase and the amplitude are allowed to vary. Although a broader range of nonlinear functions of phase and amplitude could be inferred from the reservoir response, we focus here on direct phase estimation and I/Q recovery as simple, interpretable benchmarks. Finally, we study an FMCW radar task, where the target distance is encoded in the delay between transmitted and received chirped pulses. We highlight that each reservoir model has its own nominal physical parameter set, which is fixed across all three tasks. Consequently, absolute performance on individual tasks could likely be further improved through task-specific optimization.

\subsection{Phase Estimation}

\begin{figure}[t!]
    \centering
    \includegraphics[width=\linewidth]{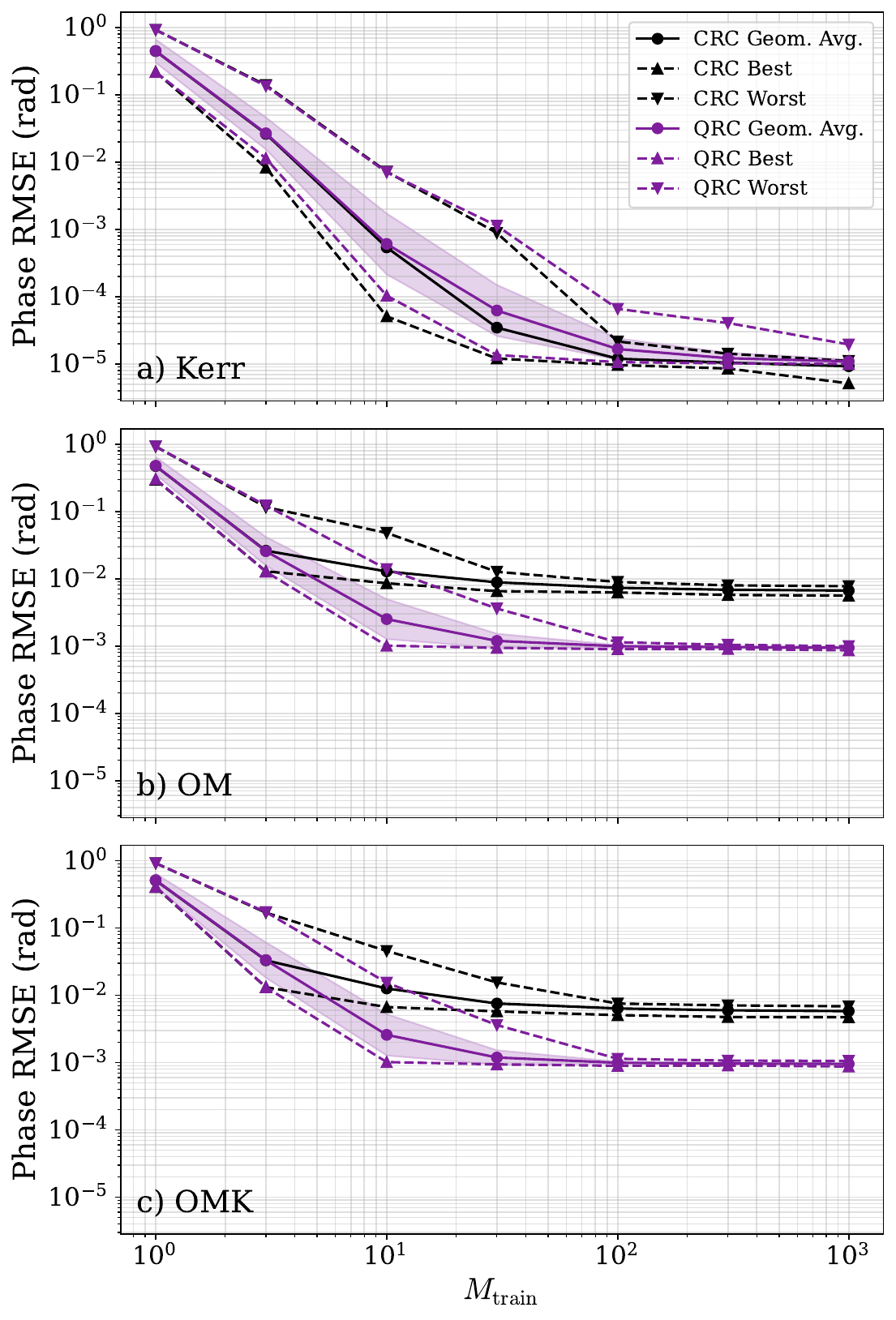}
    \caption{RMSE versus training set size for the phase estimation task using the optimal a) Kerr, b) OM, and c) OMK reservoirs with the parameter set specified in Table~\ref{tab: TABLE physical parameters}. The average performance for each reservoir is given by the circle markers and solid line, while the triangles and dashed lines show the best and worst cases for each. Quantum reservoirs are shown in purple, while their classical counterparts are given in black. The shaded region indicates the standard deviation of the quantum oscillators.}
\label{fig:phase rmse}
\end{figure}

As an initial demonstration of the information processing capacities of our systems of interest, we inject a simple sine wave into the cavity mode given by the equation
\begin{equation}
u(t) = \sin(\omega_u t + \phi).
\end{equation}
In this section, $\phi$ is an unknown parameter and training is performed on a set of $M_{\text{train}}$ uniformly sampled points from $[0,\pi/2]$, with performance demonstrated on a test set of $M_{\text{test}}=1000$ unknown phases. We capture the accuracy of a given reservoir on this task by calculating the RMSE between the estimated and actual phase $\phi$ using Eq.~\eqref{eq:rmse} and observing how the RMSE changes as we vary the number of training points $M_{\text{train}}$. As outlined in Sec.~\ref{sec:simulation-methods}, we create an ensemble of 101 parameter sets where each parameter has a standard deviation equal to $5\%$ of its mean value in order to demonstrate robustness. The ensemble test set RMSE as a function of training set size is shown in Fig.~\ref{fig:phase rmse} for each of the optimal Kerr, OM, and OMK reservoirs.

For phase estimation, the Kerr reservoir achieves the lowest absolute RMSE among the three architectures, while its quantum and classical descriptions remain broadly comparable across the learning curve under the cross-task-optimized parameter set. The OM and OMK reservoirs show a clearer quantum-classical separation, achieving a quantum enhancement across all 101 reservoir instantiations by $M_{\text{train}}=30$, and saturating to a constant $7.08$ and $6.08$ improvement in error at $M_{\text{train}}=1000$, respectively. We note that the Kerr learning curve does not exhibit the same degree of saturation as those of the OM and OMK reservoirs over the training-set sizes examined. Furthermore, the OM and OMK reservoirs exhibit a narrower distribution of prediction errors across the ensemble despite being subject to the same relative parameter variations. This narrow distribution in error is ubiquitous to the optomechanical systems for all tasks considered in this paper. The physical origins of this reduced sensitivity to parameter disorder, as well as the distinct asymptotic behaviour of the learning curves, remains subject to ongoing investigation.

\subsection{I/Q Demodulation}

\begin{figure}[t!]
    \centering
    \includegraphics[width=\linewidth]{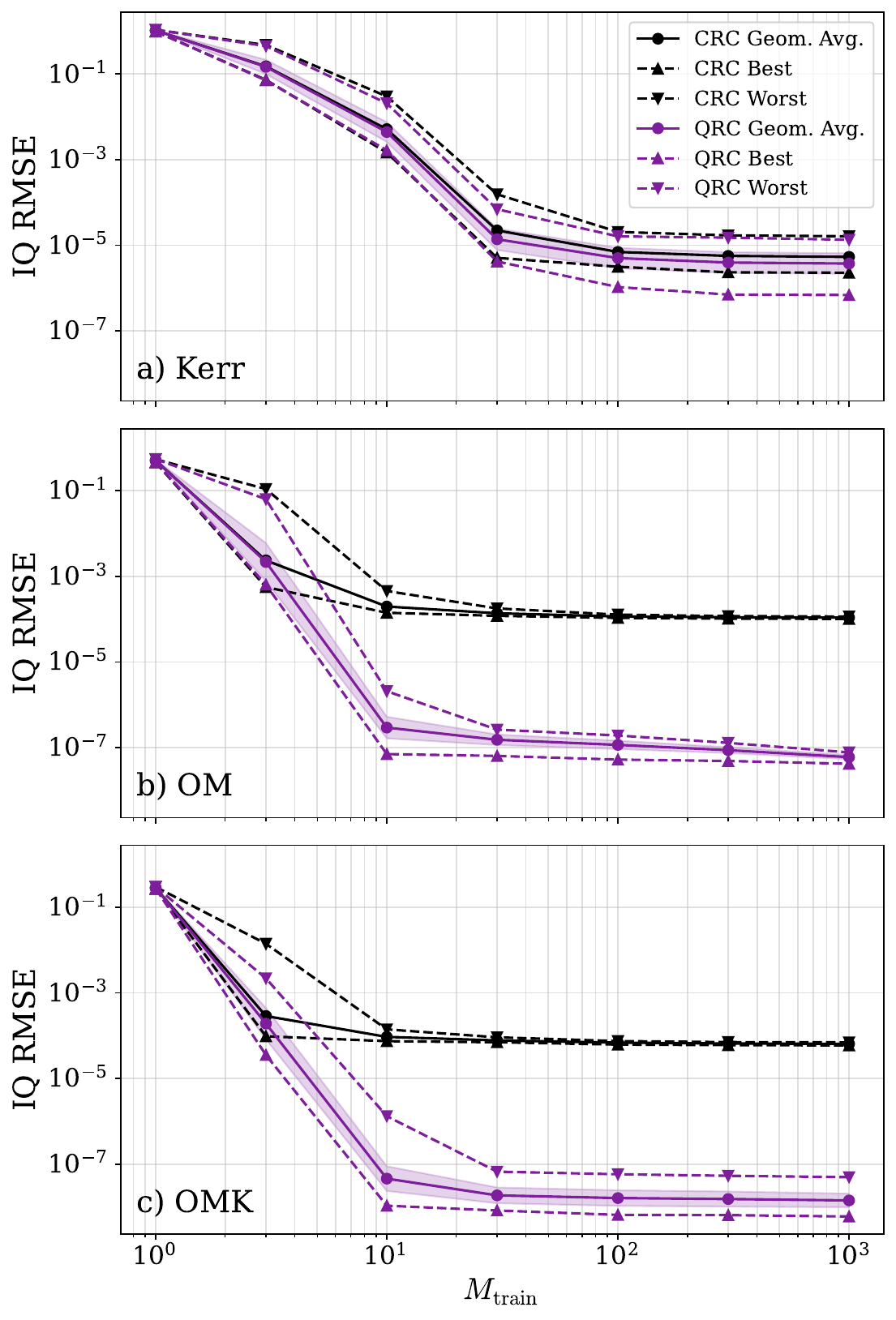}
    \caption{The readout estimates of the in-phase and quadrature components \(I=A\cos\phi\) and \(Q=A\sin\phi\) from the sampled cavity response for the optimal a) Kerr, b) OM, and c) OMK reservoirs. The parameters and formatting are the same as used in Fig.~\ref{fig:phase rmse}.}
    \label{fig:iq rmse}
\end{figure}

We next increase the complexity of the information processing task from one to two unknown parameters, varying both the phase and amplitude of the input sine wave. By modulating the signal amplitude $A$ in addition to the phase $\phi$ of $u(t)$, we demonstrate the reservoir performance on the analog electronics task of decomposing an input signal into its in-phase (I) and quadrature (Q) amplitudes \cite{franks_signal_1969}. Explicitly, this corresponds to a rescaling of the drive amplitude $\alpha$ (which is held constant as a physical parameter after cross-task optimization). With this added degree of freedom, the input signal can be rewritten as
\begin{equation}
\begin{aligned}
u(t) &= A\sin(\omega_u t+\phi) \\
&=
I\sin(\omega_u t)+Q\cos(\omega_u t),
\end{aligned}
\end{equation}
where the in-phase and quadrature components are identified as
\begin{equation}
    I=A\cos\phi,
    \qquad
    Q=A\sin\phi.
\end{equation}
For I/Q demodulation, $\phi$ is sampled uniformly over $[0,2\pi]$ and $A$ is sampled uniformly from $[0.8,1.2]$. To determine the ridge regression hyperparameter $\lambda$, the I and Q targets are fitted and validation-selected separately. The RMSE of this two-parameter example is reported as the joint RMSE: 
\begin{equation}
    \text{RMSE}_{I/Q} = \sqrt{\frac{1}{2}(\text{RMSE}_I^2 + \text{RMSE}_Q^2)},
\end{equation}
which weights the prediction errors of the in-phase and quadrature components equally.

The ensemble I/Q demodulation test-set RMSE is demonstrated in Fig.~\ref{fig:iq rmse}. We observe a similar performance for the Kerr reservoir compared to phase estimation, where the quantum dynamics provide no additional benefit, and are in this case slightly detrimental to the performance as the training set size increases. However, for the OM and OMK systems, we see significant improvement in the quantum case, achieving a quantum enhancement relative to equivalent classical models across all 101 parameter sets by $M_{\text{train}}=10$, and plateauing to a quantum RMSE below $10^{-7}$. By $M_{\text{train}}=1000$, we find over three orders of magnitude improvement in performance by including quantum dynamics, reducing error by a factor of $1809$ and $4529$ for the OM and OMK models, respectively. As such, the quantum OM and OMK models are by far the best performing, and outperform all other models by several orders of magnitude.

We note that the particular choice of $I$ and $Q$ as the target variables for this task is motivated by its straightforward and well-understood application, and in fact more complex functions of the two varying parameters $\phi$ and $A$ or $I$ and $Q$ can be straightforwardly demonstrated. Although we limit our two-parameter estimation task to direct I/Q demodulation, the ability to process information jointly encoded in the amplitude and phase of an incident electromagnetic field is central to a range of classical and quantum communication protocols, motivating extensions to higher-order modulation schemes and nonlinear channel equalization \cite{masaad_photonic_nodate,masaad_experimental_2024}, quantum-enhanced coherent-state discrimination \cite{becerra_experimental_2013,burenkov_time-resolving_2020}, and continuous-variable quantum key distribution \cite{grosshans_quantum_2003,liao_experimental_2025}.

\subsection{FMCW Radar Range Estimation}

\begin{figure}[t!]
    \centering
    \includegraphics[width=\linewidth]{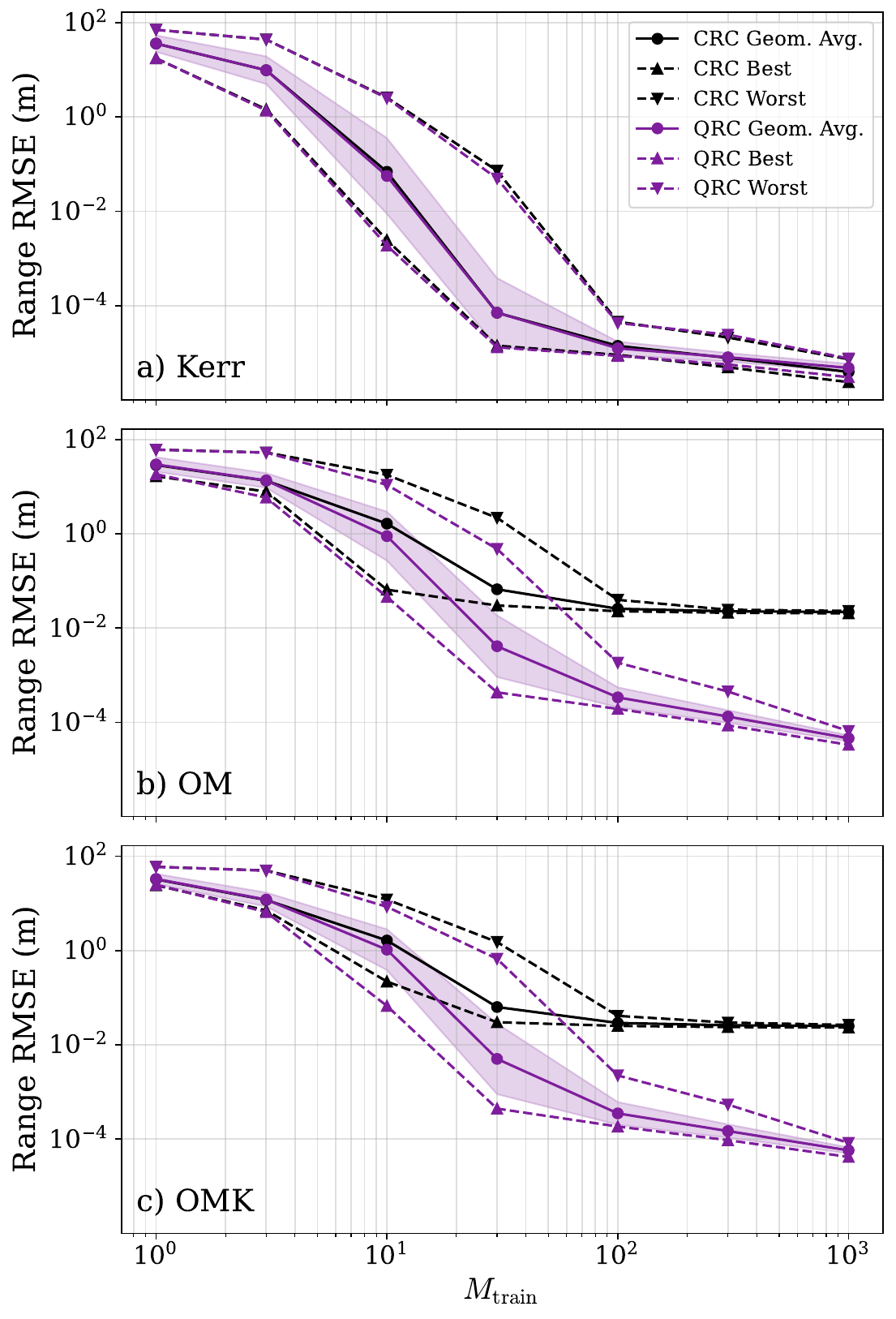}
    \caption{Range estimation in the FMCW radar task for the optimal a) Kerr, b) OM, and c) OMK reservoirs. The reservoir is driven by the superposition of the transmitted chirp and its delayed return, and is trained to infer the corresponding range directly. Reservoir parameters and plot formatting match that in Fig.~\ref{fig:phase rmse}.}
    \label{fig:fmcw rmse}
\end{figure}

We now extend the input from a single sinusoid to the superposition of two coherent waveforms. As a range-estimation example, we consider FMCW radar \cite{li_signal_2021,pace_detecting_2009}, whereby a transmitted chirped waveform is interfered with a delayed copy signal reflected back from a target at an unknown range $R$. The propagation delay of the reflected signal encodes $R$, which conventional FMCW processing recovers via the frequency difference between the transmitted and received chirps.

To see how this range information is encoded, consider a transmitted linear chirp of the form
\begin{equation}
s_T(t) = A_T\cos\left[2\pi\left(f_0t+\frac{\mu t^2}{2}\right)\right],    
\end{equation}
where $A_T$ is the amplitude of the transmitted signal, $f_0$ is the base frequency, and $\mu$ is a chirp slope characterizing the sharpness of the transmitted chirp. After a time $\tau$, the reflected signal returns to the receiver, delayed as a function of the distance between the transmitter and the object of interest. This gives a reflected signal of the form
\begin{equation}
s_R(t) = A_R\cos\left[2\pi\left(f_0(t-\tau)
+\frac{\mu(t-\tau)^2}{2}\right)+\phi_R\right],
\end{equation}
where $\phi_R$ is a possible phase accumulated upon reflection, and $\tau$ is given as a linear function of distance,
\begin{equation}
\tau = \frac{2R}{c},   
\label{eq:fmcw radar tau from range}
\end{equation}
where $c$ is the speed of light. Conventional FMCW receivers combine the transmitted and received waveforms using a mixer before processing with a low-pass filter, which results in a beat signal given by 
\begin{equation}
s_{\mathrm{B}}(t)=
\frac{A_T A_R}{2}
\cos\left[
2\pi\left(
f_b t + f_0\tau -\frac{\mu\tau^2}{2}
\right)-\phi_R
\right],
\end{equation}
with a beat frequency $f_b = \mu \tau$. Rewriting Eq.~\eqref{eq:fmcw radar tau from range} in terms of $f_b$ allows us to infer the range as
\begin{equation}
    R = \frac{c}{2\mu}f_b.
\end{equation}

In the reservoir-computing approach, no dedicated mixer or low-pass filter is required. Instead the relationship between $R$ and the superimposed input signals can be calculated by directly injecting the signal
\begin{equation}
    u(t)=s_T(t)+s_R(t)
\end{equation}
into the reservoir. Although this linear superposition does not itself generate a beat frequency component, the nonlinear reservoir dynamics produce cross-terms and history-dependent features that encode the relative delay between the two waveforms. The sampled reservoir response therefore contains information from which a trained linear readout can directly infer the target range $R$, \textit{without} intermediate processing requiring a dedicated mixer, or a subsequent low-pass filter to suppress the sum-frequency component generated by the mixing process.

In the demonstration discussed here, the target range is sampled uniformly from 50 to 150~m. This interval corresponds to echo delays from approximately $0.33$ to $1.00~\mu\mathrm{s}$. While this small range is chosen for simplicity of implementation, longer ranges are readily accessible by extending the observation window and rescaling the chirp. The FMCW results are outlined in Fig.~\ref{fig:fmcw rmse}. Similar to previous tasks, we observe the quantum and classical Kerr models remain closely matched through all training set sizes. In contrast, the quantum OM and OMK reservoirs demonstrate clear advantage by $M_{\text{train}}=100$. Here classical dynamics result in an error floor at $2$  cm, whereas the quantum models continue improving with added training data. By $M_{\text{train}}=1000$, the quantum OM and OMK errors are lower by factors of 476 and 433, respectively. Notably, outside of the classical OM and OMK reservoirs, we do not observe clear saturation within the training-set sizes considered, suggesting that further improvements may be possible with additional training data. Our subsequent analysis in Sec.~\ref{sec:analysis} suggests that weaker components of the quantum reservoir response can contain additional predictive information. While this may contribute to the continued improvement observed in certain models for FMCW ranging, the difference in saturation behaviours across tasks remains to be fully understood.

We emphasize that this framework eliminates the need for a dedicated mixer and low pass filter. In our QRC protocol, the transmitted and received signals are simply superimposed at the reservoir input, and their relative delay is encoded through the reservoir’s nonlinear dynamics simplifying the experimental setup considerably. This capability complements our broader motivation of developing near-term, advantageous analog quantum information processing using experimentally accessible observables that can be monitored continuously and in real time \cite{govia_quantum_2021}. The same architecture could be extended to accept transmitted and received quantum radar signals directly, allowing information encoded in quantum degrees of freedom \cite{chang_quantum-enhanced_2019,bourassa_progress_2020} to remain in the quantum domain throughout the nonlinear reservoir transformation and until measurement at the output. Moreover, recent developments in solid-state memristive devices suggest a potential route to implementing the final readout using high-speed analog neuromorphic hardware \cite{tanaka_recent_2019,kudithipudi_neuromorphic_2025,pfeiffer_quantum_2016}, thereby enabling an end-to-end analog quantum signal processing chain. We also note that the dimensionless formulation of our results permits, in principle, implementation across different frequency regimes. This approach could therefore serve as a valuable supplement to existing FPGA-based signal-processing architectures in ultra-low-latency applications, contingent on measurement bandwidth, noise, and end-to-end processing latency \cite{guo_experimental_2024,morozko_-situ_2025,zhang_system--chip_2024,lederman_real-time_2023,wang_all-optical_2026,davis_rf-photonic_2025}.

\section{Analysis}
\label{sec:analysis}

The learning curves above reveal substantial differences between the quantum and classical models in prediction error for each of the examined tasks, particularly for the OM and OMK reservoirs in I/Q demodulation and FMCW. We now ask what properties of the measured reservoir response accompany this improvement. In particular, we examine whether quantum dynamics generate a larger effective feature space, produce a better-conditioned representation for the linear readout, or improve the alignment between the measured response and the prediction target.

\subsection{Effective Dimension}

For a fixed measurement protocol, the computational information available to the readout is encoded in the signal matrix $S$ given in Eq.~\eqref{eq:s matrix}  \cite{tanaka_recent_2019}. The structure of this matrix characterizes how the measured reservoir responses vary across inputs, including the number of independent directions they span in feature space and whether this variation is concentrated in a few dominant directions or distributed across many. These properties can be examined through the singular-value decomposition (SVD) of the centered feature matrix, which is obtained by subtracting the mean of each feature across the training samples. This SVD is given by
\begin{equation}
    \widetilde S =U\Sigma V^{\mathsf T},
\end{equation}
where the columns of $V$ define orthogonal directions in the measured feature space, and the columns of $U$ describe the corresponding patterns of variation across input examples \cite{goodfellow_deep_2016}. The diagonal entries $\sigma_1\geq\sigma_2\geq\cdots \geq \sigma_q \geq0$ quantify the magnitude of this variation along each feature-space direction. The singular-value spectrum characterizes how broadly the reservoir response occupies feature space and how unevenly its variation is distributed among different directions. These singular values are useful quantities for analyzing the reservoir response, and will be used extensively in the remainder of this work. 

\begin{figure}[t]
    \centering
    \includegraphics[width=\linewidth]{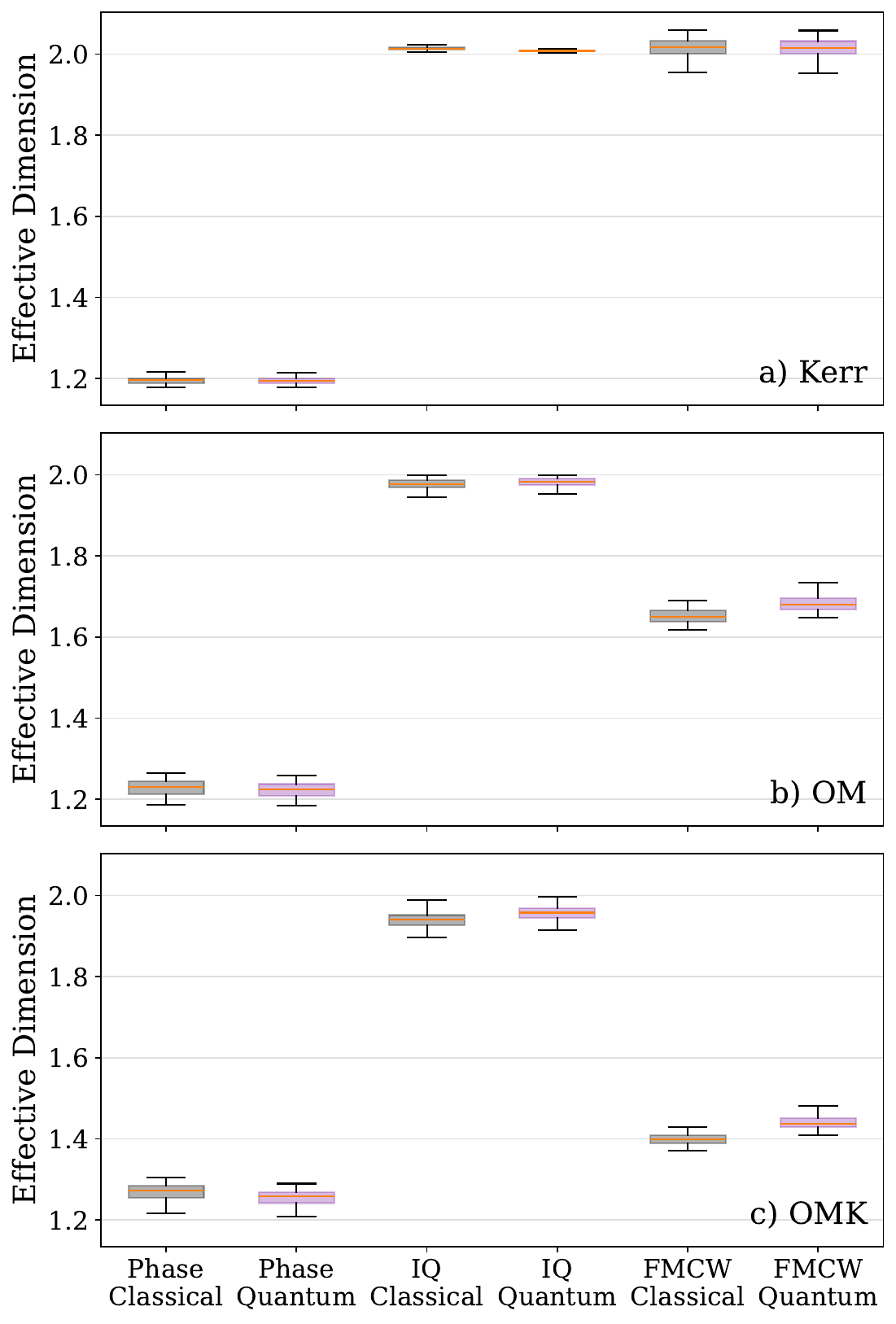}
    \caption{Entropy effective dimension \(d_{\mathrm{eff}}\) of the centered \(1000\times24\) training-feature matrix for the a) Kerr, b) OM, and c) OMK reservoirs across the three considered tasks. Each box summarizes the ensemble of reservoir realizations for the indicated classical or quantum model, with the top and bottom black bars demonstrating the extrema. The shaded areas correspond to the 25th and 75th percentiles and the orange horizontal bars indicate the median value. Despite the 24 sampled temporal features, the response variance is concentrated in only a small number of dominant singular directions.}
    \label{fig:effective-dimension}
\end{figure}

A key statistic calculable after we obtain the singular values is the effective dimension of $\widetilde S$. We first obtain the normalized spectral powers,
\begin{equation}
    p_k=\frac{\sigma_k^2}{\sum\limits_j \sigma_j^2},
\end{equation}
which give the fraction of the total feature-space variance carried by the $k$th singular direction. From this distribution, we define the entropy effective dimension \cite{roy_effective_2007,stepney_physical_2024},
\begin{equation}
    d_{\mathrm{eff}}
    =
    \exp\left(-\sum_k p_k\ln p_k\right).
\end{equation}
This quantity is equal to one when all measured variance is concentrated in a lone singular direction and approaches $q$ when the variance is distributed uniformly across all $q$ directions. It therefore provides a continuous measure of how many feature-space directions effectively contribute to the observed reservoir response. If the quantum performance improvement arose primarily because quantum dynamics opened additional independent feature directions, one would expect the quantum reservoirs to exhibit a systematically larger $d_{\mathrm{eff}}$ than their paired classical equivalents. Figure \ref{fig:effective-dimension} does not show such a systematic increase in effective dimension between the classical and quantum reservoirs. Although each readout contains 24 temporal samples, the variance of $\widetilde S$ is concentrated within only a few dominant singular directions. Moreover, for a given task and reservoir architecture, $d_{\mathrm{eff}}$ remains narrowly distributed across the ensemble of physical-parameter realizations and changes only weakly between the classical and quantum descriptions.

The task dependence of $d_{\mathrm{eff}}$ is physically intuitive. Phase estimation samples an effectively one-dimensional family of input waveforms, whereas I/Q recovery varies two independent input parameters and consequently explores a broader region of the measured response manifold. Note that this correspondence should not be interpreted as a general equality between the number of target parameters and $d_{\mathrm{eff}}$, which also depends on the input distribution, reservoir operating point, measured observable, and sampling protocol. Nevertheless, in these examples it suggests that the variation encoded in $S$ is concentrated into only a small number of dominant singular directions, with similar values across both classical and quantum models for all reservoirs and tasks.

Therefore, despite significant performance improvements exhibited by the quantum OM and OMK reservoirs, these improvements are not accompanied by a systematic increase in effective dimension. This suggests that the observed quantum enhancement does not arise simply from a broader distribution of variance across the measured feature space. This is likely because effective dimension provides only a global characterization of the singular-value spectrum and does not establish whether individual directions contain useful predictive information. In particular, comparatively weak singular modes may contribute little to the overall response variance while remaining highly informative about the target. Moreover, reservoirs with similar effective dimensions may exhibit substantially different singular-value distributions, particularly among their weaker modes, leading to differences in numerical conditioning and the stability of the linear readout. 

\subsection{Condition Number}

We next examine the anisotropy of the feature matrix, quantified by the condition number \cite{goodfellow_deep_2016}, to determine whether the quantum reservoirs provide a more readily resolvable representation of the input. The effective condition number of a matrix is given by
\begin{equation}
    \kappa_S = \frac{\sigma_1}{\sigma_r},
\end{equation}
where $\sigma_1$ is the largest singular value and $\sigma_r$ is the smallest singular value retained above the float64 numerical-rank tolerance. Singular values below this tolerance are treated as numerically unresolved, preventing exact or floating-point-level null directions from artificially dominating the condition number.

\begin{figure}[t!]
    \centering
    \includegraphics[width=\linewidth]{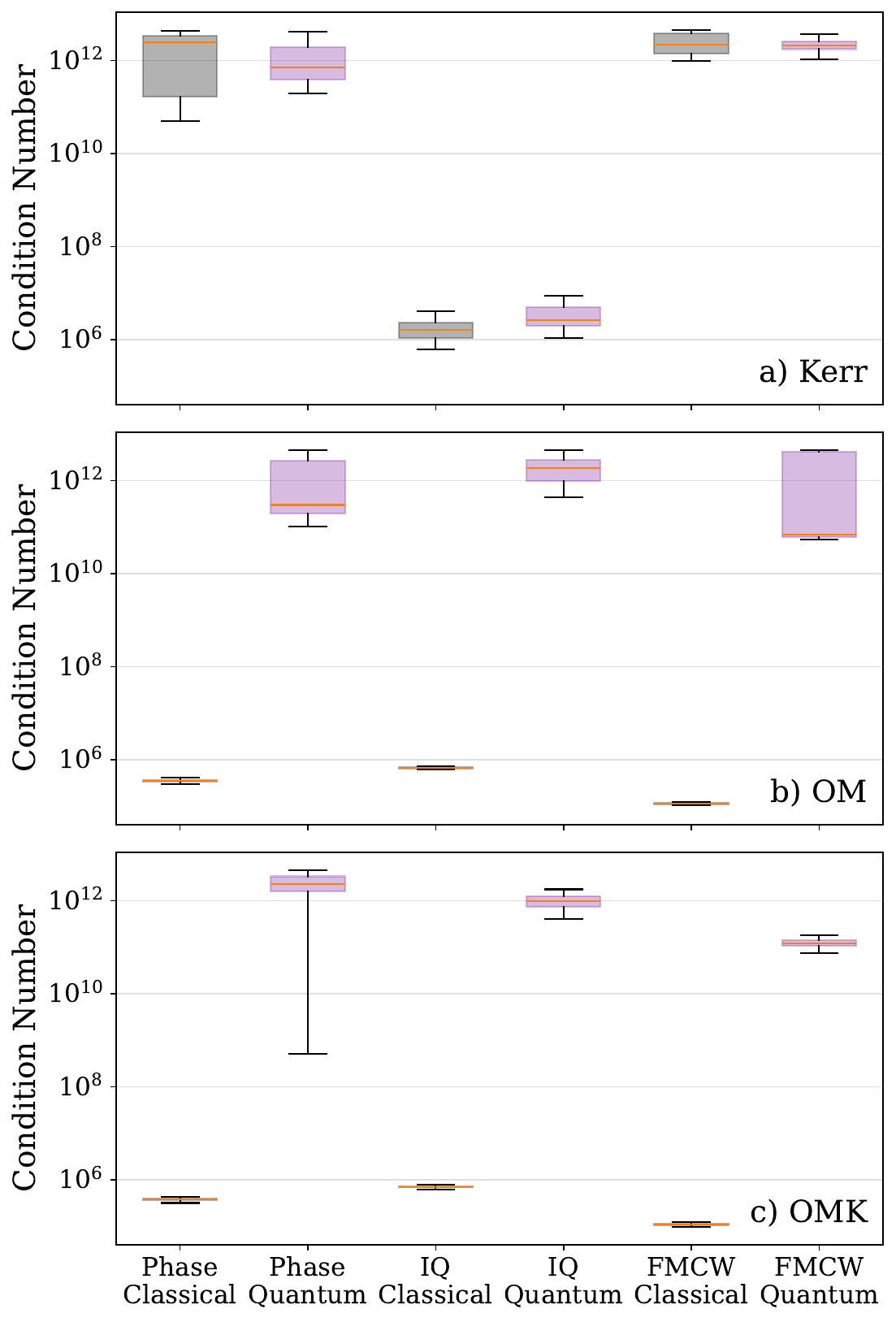}
    \caption{Condition number $\kappa_S=\sigma_1/\sigma_r$ of the centered training-feature matrix for the a) Kerr, b) OM, and c) OMK reservoirs. The condition number is evaluated on the numerically retained singular subspace, excluding exact structural null modes. Notably, the quantum OM and OMK reservoirs achieve substantially improved predictive accuracy without a corresponding improvement in numerical conditioning. Plotting conventions are identical to Fig. \ref{fig:effective-dimension}}.
    \label{fig:condition-number}
\end{figure}

\begin{figure*}[t!]
    \centering
    \includegraphics[width=0.9\textwidth]{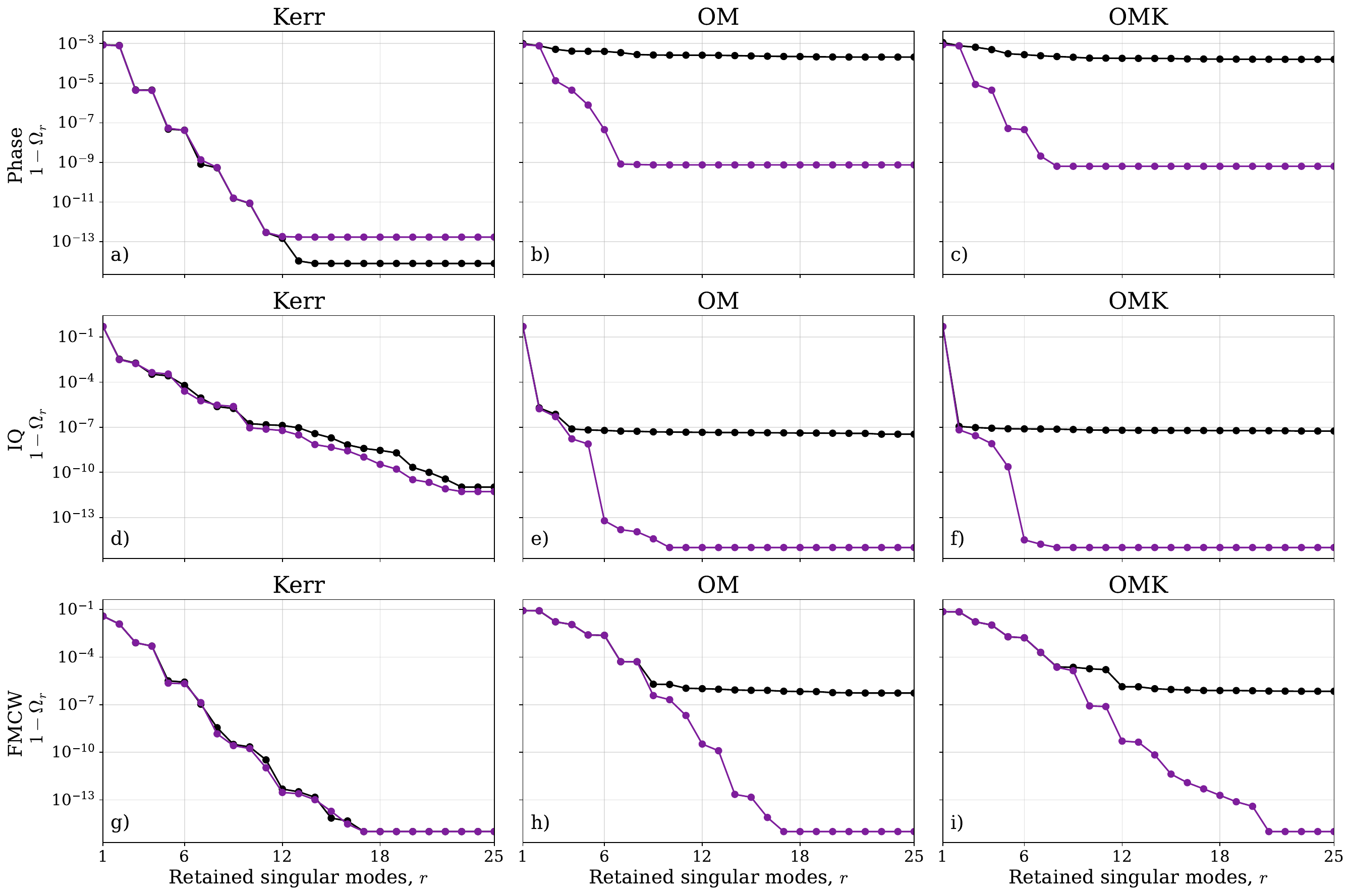}
    \caption{Training set mode-resolved residual target alignment ($1-\Omega_r$) for the Kerr (left), OM (center), and OMK (right) reservoirs across phase estimation (top), I/Q demodulation (middle), and FMCW range estimation (bottom). For each retained-mode count \(r\), \(\Omega_r\) is the fraction of centered training-target variance contained within the subspace spanned by the first \(r\) left singular vectors of the centered training-feature matrix. Classical and quantum results are shown in black and purple, respectively. Smaller values indicate that the first \(r\) singular modes collectively account for a larger fraction of the training-target variation.}
    \label{fig:target alignment}
\end{figure*}

A large $\kappa_S$ indicates that $S$ occupies some feature-space directions much more weakly than others. In an unregularized least-squares inversion, perturbations and noise along these weak directions are strongly amplified due to large fitted coefficients. Ridge regularization suppresses this sensitivity, but a large condition number nevertheless indicates that some available directions may be difficult to resolve experimentally. If improved conditioning were responsible for the quantum performance enhancement, the quantum branches should exhibit systematically smaller $\kappa_S$ than their classical controls. Fig.~\ref{fig:condition-number} shows the opposite for the OM and OMK systems. For both OM and OMK, the classical median condition numbers lie at approximately $10^5$, whereas the quantum medians are on the order of $10^{12}$, approaching the effective limit imposed by the float64 numerical-rank tolerance. Despite this poorer conditioning, the quantum OM and OMK reservoirs achieve markedly lower prediction error, particularly for I/Q recovery and FMCW ranging. In contrast, the Kerr reservoir exhibits comparable condition numbers between its classical and quantum descriptions for each task, although these vary by approximately six orders of magnitude between targets.

As such, improved numerical conditioning likewise does not explain the observed quantum--classical separation. Somewhat counterintuitively, the quantum OM and OMK reservoirs achieve substantially lower prediction errors despite exhibiting more poorly conditioned feature matrices. When considered jointly with the effective-dimension analysis in Fig.~\ref{fig:effective-dimension}, the substantially poorer conditioning of the quantum OM and OMK reservoirs suggests that the inclusion of quantum dynamics primarily modifies the weaker components of the singular-value spectrum of $S$, without substantially redistributing variance among its dominant components. Whether these weaker feature-space directions contain computationally useful information cannot be established from either metric alone, motivating a more direct analysis of their alignment with the prediction target. We therefore turn to a mode-resolved analysis of target alignment to investigate whether weaker singular directions of the reservoir response capture task-relevant information that is not apparent from these global metrics.

\subsection{Mode-Resolved Target Alignment}

\begin{figure*}[t!]
    \centering
    \includegraphics[width=0.9\textwidth]{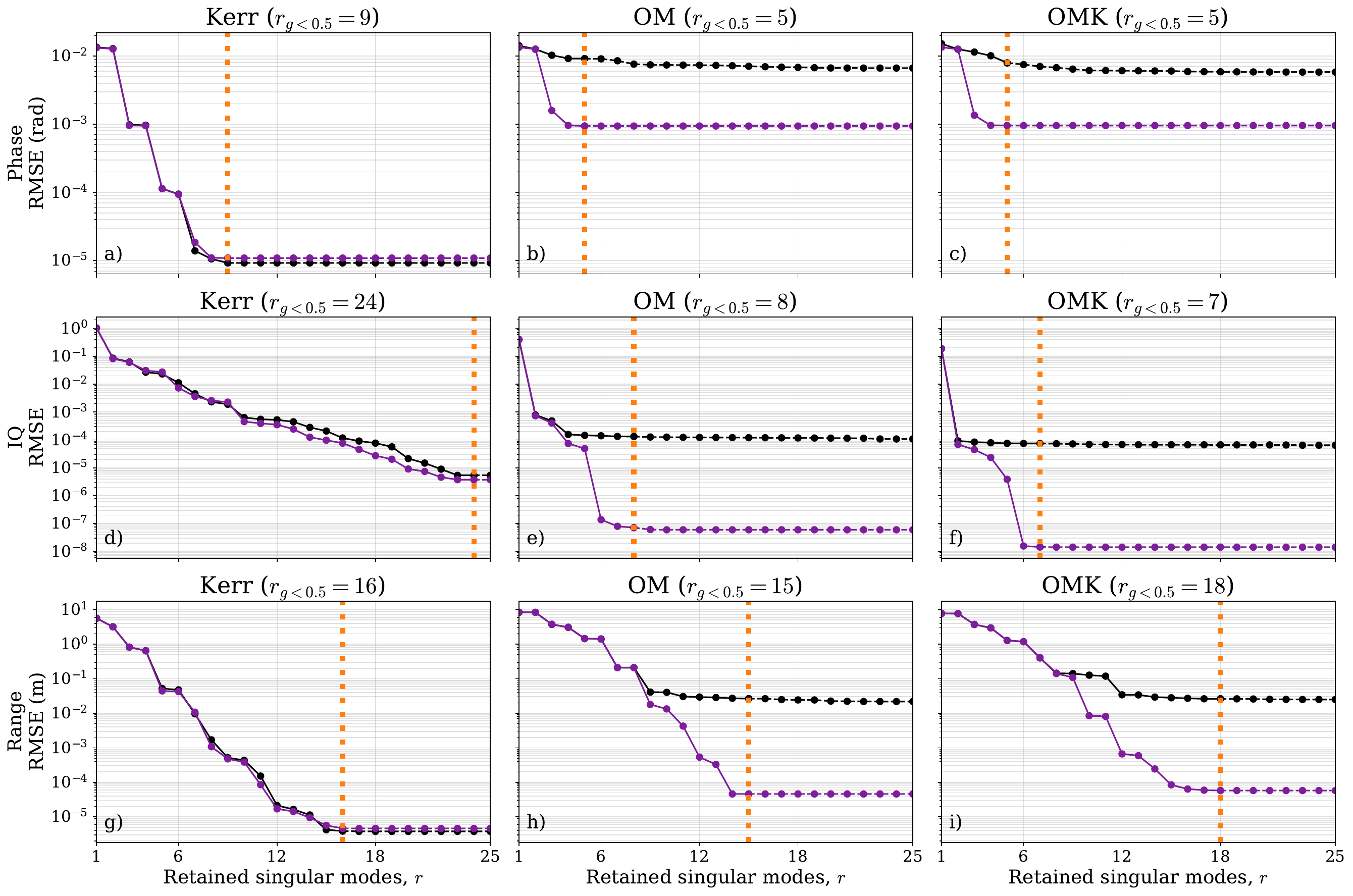}
\caption{Testing set mode-resolved performance for the Kerr (left), OM (center), and OMK (right) reservoirs across phase estimation (top), I/Q demodulation (middle), and FMCW range estimation (bottom). For each retained-mode count \(r\), the centered training-feature matrix is projected onto its first \(r\) singular modes and a ridge readout is fitted, with the regularization parameter selected independently using validation data. Curves show the geometric-mean RMSE on the untouched test set for the classical (black) and quantum (purple) descriptions. The dotted orange line marks the first mode for which the median transmission of the newly included mode, \(g_r=\sigma_r^2/(\sigma_r^2+\lambda)\), falls below \(0.5\) in either branch, indicating that the validation-selected readout has begun to substantially suppress that mode. The OM and OMK quantum reservoirs achieve pronounced error reductions before or near this attenuation boundary, whereas their classical performance saturates at substantially higher error.
}
    \label{fig:singular-mode-cutoff}
\end{figure*}

The preceding diagnostics do not appear to support two global explanations for the observed quantum--classical performance separation. We therefore ask a more task-specific question, and inquire if the quantum dynamics encode the desired target more strongly among accessible components of the reservoir response \cite{hulser_deriving_2023}. As described above, the columns of the $U$ matrix characterize the orthogonal sample-to-sample variation associated with each SVD component of the reservoir response. For a centered target vector $\bar y$, we quantify the fraction of target variance contained within the first $r$ response modes as
\begin{equation}
    \Omega_r =
    \frac{
        \left\|U_r U_r^{\mathsf T}\bar y\right\|_2^2
    }{
        \left\|\bar y\right\|_2^2
    },
\end{equation}
where \(U_r\) contains the first \(r\) left singular vectors. Rather than selecting a fixed mode cutoff, we evaluate \(\Omega_r\) across the complete singular-mode spectrum and plot the residual target fraction, \(1-\Omega_r\), on a logarithmic scale. Figure \ref{fig:target alignment} shows that the leading modes capture much of the target variation in both the classical and quantum descriptions. However, the mode-resolved residual reveals substantial differences that are obscured when \(\Omega_r\) is close to unity. For the OM and OMK reservoirs, the quantum residual continues to decrease as intermediate-ranked modes are included, whereas the corresponding classical residual generally saturates at a substantially higher residual. The Kerr quantum and classical responses remain more closely aligned across the mode spectrum. These results indicate that target-relevant information is distributed across a broader range of singular modes in the quantum OM and OMK responses than in their classical counterparts.

\subsection{Mode-Resolved Predictive Structure} 

The mode-resolved target-alignment analysis above characterizes how completely the training target is represented within successive singular subspaces of the reservoir response. Although the leading modes capture the dominant target variation in both classical and quantum descriptions, the residual alignment reveals that a broader distribution of task-relevant data is made accessible to the linear readout by the inclusion of the quantum dynamics. Because target alignment is evaluated exclusively on the training set, however, it does not establish whether this additional structure generalizes to unseen inputs. We therefore test its out-of-sample predictive utility using mode-resolved readout fits.

For each realization and branch, we compute the singular-value decomposition of the centered training-feature matrix and construct its rank-\(r\) approximation,
\begin{equation}
    \widetilde S_r
    =
    U_r\,\mathrm{diag}(\sigma_1,\ldots,\sigma_r)V_r^{\mathsf T},
\end{equation}
where \(U_r\) and \(V_r\) contain the first \(r\) left and right singular vectors, respectively. The training, validation, and test features are projected onto the first \(r\) training-derived right singular vectors, with every split centered using the training-feature mean. At each retained-mode count, a ridge readout is fitted on the training set and its regularization parameter is selected using the validation set. The selected readout is then evaluated on the untouched test set. The resulting curves therefore show how predictive performance changes as successively lower-variance singular directions are made available to the regularized readout, without using test data for model selection.

We additionally track the ridge transmission of the newly included mode \cite{goodfellow_deep_2016, hastie_elements_2009},
\begin{equation}
    g_r=\frac{\sigma_r^2}{\sigma_r^2+\lambda_r},
\end{equation}
where \(\lambda_r\) is the validation-selected regularization parameter at retained-mode count \(r\). In Fig.~\ref{fig:singular-mode-cutoff}, the orange line marks \(r_{g<0.5}\), the first mode for which the median \(g_r\) falls below \(0.5\) in either branch. This boundary indicates that the selected readout has begun to suppress the newly included mode substantially. 

Comparison between Fig.~\ref{fig:target alignment} and Fig.~\ref{fig:singular-mode-cutoff} shows a close qualitative correspondence between mode-resolved target alignment and held-out predictive performance. For the OM and OMK reservoirs, the quantum feature space continues to capture residual target variation as modes beyond the dominant subspace are included. Over a similar range of modes, the quantum test RMSE continues to decrease, whereas the corresponding classical alignment and predictive performance generally saturate at substantially higher values. This distinction is most pronounced for I/Q demodulation and FMCW ranging. Phase estimation exhibits a related but smaller separation, while the quantum and classical Kerr curves generally evolve more closely together in both alignment and held-out prediction error.

Taken together, these results support the interpretation that the quantum--classical performance separation is associated with the organization of task-relevant information across the measured feature space. The advantage is not accompanied by a substantially larger effective dimension or improved conditioning. Instead, lower-variance directions of the quantum OM and OMK feature maps are more strongly aligned with residual target structure, and validation-regularized readouts use this structure to reduce prediction error on unseen data. This localizes the computational distinction to the mode-resolved predictive structure of the observable trajectory, but does not identify the physical quantum process responsible for creating it. Determining whether the improved alignment originates from quantum correlations, entanglement,  fluctuations, non-Gaussian state structure, or some other aspect of the complete open-system dynamics will be the subject of future studies.

\section{Conclusion}
\label{sec:conclusions}

We have investigated the native dynamics of one-mode nonlinear self-Kerr oscillators and two-mode optomechanical cavities, both with and without a cavity Kerr nonlinearity. Studying these systems, we compared the full open-system quantum dynamics with paired mean-field classical models under identical physical parameters, input waveforms, measurement protocols, and readout procedures. We evaluated these reservoirs on increasingly sophisticated inference tasks, progressing from single-parameter phase estimation to simultaneous I/Q demodulation and finally to FMCW ranging, where the target is encoded in the relative timing of multiple waveform components. We show that the quantum systems realize a useful computational resource for analog information processing.

Across this progression, we identify regimes in which retaining the full quantum dynamics produces a striking reduction in held-out test set prediction error. The strongest separation for the chosen physical parameters occurs in optomechanical systems. For the OM and OMK reservoirs, the quantum models reduce error by more than three orders of magnitude for I/Q demodulation and by more than two orders of magnitude for FMCW range estimation relative to their paired mean-field classical descriptions. Meanwhile, a modest improvement is observed for these reservoirs when comparing the quantum and classical models for the task of phase estimation. The improvement is task- and architecture-dependent rather than universal. The quantum and classical implementations of the Kerr reservoirs, for example, remain substantially more comparable under the cross-task optimized operating points considered here. Nevertheless, the magnitude of the separation on I/Q demodulation and FMCW ranging demonstrates that the full quantum dynamics of the optomechanical systems can provide a substantial performance advantage on nontrivial analog inference tasks. This performance could likely be substantially improved with specific task-targeted optimization compared to the cross-task optimization examined here.

A noteworthy result is that we retain a single nominal physical parameter set for each architecture across all three tasks. The quantum OM and OMK reservoirs consequently achieve substantial performance improvements across distinct signal-processing problems without requiring changes to their underlying physical parameters. Experimentally, this would mean that a single device could act as a versatile processor to tackle various tasks without having to reconfigure its parameters. Furthermore, we demonstrate that the benefits of retaining quantum dynamics extend beyond enhanced accuracy on an individually optimized task for a suitable reservoir. That is, quantum dynamics can also improve the computational versatility of a fixed physical reservoir, allowing the same device configuration to better support different inference problems through changes to the input protocol and trained linear readout. We hypothesize that this improved cross-task performance likely results from the multi-modal and multi-timescale characteristics of the optomechanical platform.

Our feature-space analysis identifies where this improvement appears in the measured reservoir response. It is not accompanied by a larger effective dimension or better numerical conditioning. Instead, mode-resolved target alignment reveals that lower-variance singular modes of the quantum OM and OMK responses capture substantially more of the residual target variation than the corresponding classical modes. The same modes produce additional reductions in held-out test error under validation-selected ridge regularization, whereas the classical performance saturates at a higher error. The observed advantage is therefore associated with a more task-aligned organization of information within the feature map given by quantum dynamics, rather than simply a larger or better-conditioned feature space. This behaviour is much weaker in the self-Kerr reservoir.

The present analysis does not yet identify the specific physical origin of these predictive components. Determining whether they arise from quantum correlations, entanglement, fluctuations, non-Gaussian state structure, modified multimode memory, or another aspect of the open-system quantum dynamics will require a more direct dynamical analysis. Likewise, the present results are based on ideal quadrature expectation-value measurements. Establishing an experimentally robust advantage will require assessing the resilience of the predictive information carried by these weaker components to realistic measurement noise. This will likely necessitate the joint optimization of the physical reservoir and measurement protocol to maximize the experimental accessibility of this information.

We note that these results motivate a systematic approach to the design of physical quantum reservoirs. Here, the Hamiltonian, dissipative dynamics, and measured observables would be engineered to generate favourable computational structure directly \cite{thanasilp_exponential_2024,hu_tackling_2023,cao_liouvillian_2026,kubler_inductive_2021, martinez-pena_dynamical_2021}. A predictive theoretical connection between the physical properties of a quantum system and the classes of computational functions it can implement would provide a basis for the analytical design of neuromorphic quantum information processing devices. This would result in a rigorous \textit{a priori} identification of opportunities for quantum enhancement within the constraints of NISQ hardware outside of gate-based models.

Our results also complement emerging approaches in the QML community \cite{xiong_fundamental_2025,ivaki_optimal_2026,kobayashi_edge_2026} seeking to circumvent the trainability challenges associated with the variational optimization of parameterized quantum circuits, particularly the emergence of barren plateaus \cite{mcclean_barren_2018,holmes_connecting_2022}. Quantum reservoir computing embodies this computational paradigm by exploiting the intrinsic dynamics of a fixed quantum system to generate computationally useful feature maps, with task-specific learning confined to the classical readout. Our findings motivate the further development of continuous-variable, post-variational QML architectures in which nonlinear open-system dynamics constitute the underlying computational resource.

From an experimental perspective, the flexibility with which nonlinear interactions and characteristic timescales can be engineered in optomechanical systems and their superconducting circuit analogues presents several promising routes toward hardware implementation. Of particular practical interest is the possibility of augmenting existing high-performance digital information processing pipelines with high-bandwidth quantum analog coprocessors, supplementing the limitations of digital electronics, including FPGAs \cite{zhang_system--chip_2024,van_assche_real-time_2026,wang_all-optical_2026}. Alongside improvements in predictive accuracy, potential reductions in processing latency or enabling more sophisticated computation within existing latency constraints could be explored. Furthermore, the ability to directly process incident electromagnetic fields motivates extensions to quantum sensing and communication protocols, whereby information encoded in quantum degrees of freedom is processed prior to measurement, furthering potential quantum enhancement \cite{mele_exponential_2026,ghosh_quantum_2019,kannan_exponential_2026,khan_quantum_2026, senanian_microwave_2024,angelatos_reservoir_2021}. Together, these directions motivate the development of optomechanical quantum analog processors, whereby the intrinsic dynamics of engineered quantum systems are exploited as computational resources, both as standalone information processors and as components of heterogeneous classical--quantum computing architectures.

\section{Acknowledgements}
This work was supported by the University of Waterloo, Faculty of Engineering; The Institute for Quantum Computing; the Natural Sciences and Engineering Research Council of Canada (RGPIN-2024-04145, ALLRP 588316-23, and ALLRP 613978-25); the Canada First Research Excellence Fund; Compute Ontario and the Digital Research Alliance of Canada. L.C.G. Govia's work was supported by the FABrIC project managed by CMC Microsystems and funded by the Government of Canada.
\bibliography{QRC1}

\end{document}

%% file: preamble.tex
\documentclass[
    aps,
    prl,
    secnum,
    nofootinbib,
    superscriptaddress,
    twocolumn,
    floatfix,
    letterpaper
]{revtex4}

\usepackage[normalem]{ulem}

\usepackage[margin=1.54cm]{geometry}

\usepackage{amsmath}
\usepackage{amssymb}

\usepackage{graphicx}
\graphicspath{{./figs/}}

\usepackage{tikz}
\usetikzlibrary{arrows.meta,decorations.pathmorphing,positioning,calc
}
\usepackage{svg}

\usepackage{xcolor}

\usepackage{hyperref}
\hypersetup{
    colorlinks=true,
    linkcolor=blue,
    citecolor=magenta,
    urlcolor=red
}